\documentclass[conference]{IEEEtran}
\IEEEoverridecommandlockouts
\usepackage{cite}
\usepackage{amsmath,amssymb,amsfonts}
\usepackage{graphicx}
\usepackage{textcomp}
\usepackage{xcolor}
\usepackage{multirow}
\usepackage{booktabs}
\graphicspath{{figures/}}

\newcommand{\HPWL}{\text{HPWL}}
\newcommand{\GP}{\text{GP}}
\newcommand{\PINN}{\text{PINN}}
\newcommand{\PINNs}{\text{PINNs}}

\newcommand{\objL}{\mathcal{L}}
\newcommand{\Tbnd}{\partial\Omega}
\newcommand{\vect}[1]{\mathbf{#1}}
\newcommand{\bench}[1]{\textit{#1}}
\newcommand{\Tpxy}{T^{\mathrm{pxy}}}
\newcommand{\Tpinn}{T^{\mathrm{PINN}}}

\begin{document}

\title{Differentiable Thermal Proxies for Face-to-Face 3D Placement with \PINN{} Audit}

\author{\IEEEauthorblockN{Xiao Wang, Yan Huo, Hai-Liang Li, Hui Miao, Xu Yang, and Bei-Ping Yan}
\IEEEauthorblockA{\textit{AECS Department} \\
\textit{Hong Kong Applied Science and Technology Research Institute (ASTRI)}\\
Hong Kong, P.R. China \\
ericwang@astri.org}
}

\maketitle

\begin{abstract}
Face-to-face (F2F) three-dimensional integration improves interconnect density yet suffers severe vertical thermal coupling. Conventional global placement (\GP) algorithms primarily optimize half-perimeter wirelength (\HPWL) and cell density, whereas rigorous thermal verification is delayed until placement converges completely. After placement convergence, cell relocation can hardly eliminate concentrated thermal hotspots. To tackle this bottleneck, we embed a differentiable thermal proxy into the 3D global placement (GP3D) pipeline. We further propose a decoupled 3D \PINN{} as the post-placement thermal evaluator, using identical die-level heat-source maps for audit. We perform extensive experiments on four standard OpenROAD benchmark circuits. The experimental results indicate that the proposed thermal proxy dynamically reshapes thermal hotspot distributions during placement iterations. \HPWL{} after detailed placement (DP) can be reduced by up to $32 \%$. Meanwhile, the chip 95-percentile temperature $T_{p95}$ and peak temperature $T_{\max}$ characterized by the 3D \PINN{} decrease by a maximum of $18 \%$.
\end{abstract}


\section{Introduction}
F2F 3D SoC stacking delivers shortened inter-tier interconnects and enables heterogeneous integration~\cite{zhao2025toward}. However, vertical power accumulation inevitably induces severe cross-layer thermal coupling, which severely degrades circuit timing performance, electromigration reliability, and manufacturing yield.

GPU-accelerated gradient-based placers such as DREAMPlace~\cite{lin2019dreamplace} can efficiently minimize \HPWL{} and cell density penalties. Nevertheless, high-fidelity thermal analysis tools, including analytical thermal solvers~\cite{zhang2025analytical} and iterative electrothermal co-optimization flows~\cite{naeim2025iterative}, are conventionally executed after full \GP{} convergence. Consequently, there remains insufficient movable cell space to mitigate hotspots thoroughly. Existing thermal-aware placement strategies fall into two categories: they either integrate precise PDE solvers into every placement iteration which incurs severe computation overhead, or merely fix hotspots after legalization with limited adjustment range. To overcome this dilemma, we decouple lightweight thermal guidance during GP3D from accurate physics-based thermal auditing after placement converges.

\PINNs~\cite{raissi2019physics,zobeiry2021physics} provide physics-consistent approximations for steady-state heat conduction and are well suited to auditing converged 3D layouts. This work proposes a GP3D flow with a differentiable thermal proxy during placement and a 3D \PINN{} auditor after placement convergence.

\section{Proposed Method}
Our flow augments GP3D with a differentiable thermal proxy during placement and a 3D \PINN{} evaluator which predicts a physics-based 3D field $T_\theta(x,y,z)$after convergence, both using the tier-partitioned heat-source grids below. Let $\vect{p}$ denote movable-cell coordinates, GP3D minimizes
\begin{equation}
\objL=\objL_{\mathrm{wl}}+\objL_{\mathrm{den}}+\lambda\objL^{3\mathrm{D}}_{\mathrm{heat}},
\label{eq:total_loss}
\end{equation}
where $\objL_{\mathrm{wl}}$ and $\objL_{\mathrm{den}}$ are \HPWL{} and density penalties, $\objL^{3\mathrm{D}}_{\mathrm{heat}}$ is the proxy thermal loss, and $\lambda$ controls the trade-off between wirelength and thermal cost.

\subsection{Tier-Split Heat Source Modeling}
Both thermal modules consume an identical tier-partitioned heat-source grid derived from OpenROAD~\cite{ajayi2019toward} Liberty-based per-cell powers. For each movable instance, we look up the cell or macro type and estimate
\begin{equation}
P_i = P_{\mathrm{leak},i} + P_{\mathrm{int},i} + P_{\mathrm{sw},i},
\label{eq:cell_power}
\end{equation}
where $P_{\mathrm{leak},i}$ is the library leakage term, $P_{\mathrm{int},i}$ sums Liberty internal-power terms weighted by pin toggle rates (clock pins at $f_{\mathrm{clk}}$, data pins at $\alpha_i f_{\mathrm{clk}}$), and $P_{\mathrm{sw},i}=\frac{1}{2}C_{\mathrm{load},i}V_{\mathrm{dd}}^2 f$ estimates switching power. Each data-pin activity factor $\alpha_i$ is sampled uniformly from $[\alpha_{\min},\alpha_{\max}]$ under fixed random seeds. Sign-off flows would instead adopt realistic toggle rates from gate-level simulation.

We split each cell power $P_i$ across the two stacked dies via tier weights $w_{\ell,i}$ ($\ell\in\{0,1\}$, $\sum_\ell w_{\ell,i}=1$), forming die-level contributions $P_{\ell,i}=P_i w_{\ell,i}$. GP3D assigns each movable cell a normalized vertical coordinate $z_i\in[0,1]$. Soft partitioning sets $w_{1,i}=\sigma\!\big(k(z_i-\frac{1}{2})\big)$ and $w_{0,i}=1-w_{1,i}$, where $\sigma(\cdot)$ is the logistic function and $k{>}0$ controls boundary sharpness. Setting $k{=}0$ enforces hard die assignment. Each $P_{\ell,i}$ is accumulated into the $(x_i,y_i)$ bin of an $N_x{\times}N_y$ grid, producing tier heat maps $q_0$ and $q_1$ for the proxy and \PINN{}.

\subsection{Differentiable Thermal Proxy}
The proxy maps tier heat sources $q_\ell$, $\ell\in\{0,1\}$, to $\objL^{3\mathrm{D}}_{\mathrm{heat}}$ in \eqref{eq:total_loss}. Lateral spreading on each die is emulated by two rounds of separable Gaussian filtering,
\begin{equation}
\Tpxy_{\ell}=\mathcal{G}_{\sigma}\!\big(\mathcal{G}_{\sigma}(q_\ell)\big),\quad \ell\in\{0,1\},
\label{eq:proxy_smooth}
\end{equation}
where $\mathcal{G}_{\sigma}(\cdot)$ denotes convolution with a length-$K$ separable Gaussian kernel of standard deviation $\sigma$; $\Tpxy_{\ell}$ is a differentiable hotspot surrogate on the bin grid (a.u.), distinct from the physical temperature $T_\theta$ in Sec.~II-D. Let $(u,v)$ index the $N_x{\times}N_y$ spatial bins, with cross-die coupling given by $S_{u,v}=\Tpxy_{0,u,v}+\Tpxy_{1,u,v}$. Hotspot severity is penalized via a differentiable soft maximum over all bins:
\begin{equation}
\objL^{3\mathrm{D}}_{\mathrm{heat}}=\frac{1}{\beta}\log\!\sum_{u,v}\exp\!\big(\beta S_{u,v}\big),
\label{eq:proxy_loss}
\end{equation}
where $\beta>0$ controls approximation sharpness. \eqref{eq:proxy_loss} back-propagates hotspot gradients to cell positions.

\subsection{3D \PINN{} Thermal Auditor}
After GP3D converges, a 3D MLP $T_\theta(x,y,z)$ is trained on collocation points to approximate the steady-state temperature field governed by
\begin{equation}
-\kappa\nabla^2 T(\vect{x})=q(\vect{x}),\quad T|_{\Tbnd}=0,
\label{eq:heat_pde}
\end{equation}
where $q(x,y,z)=(1-z)q_0(x,y)+zq_1(x,y)$ interpolates tier heat maps along the stack.

\section{Experimental Results}
We evaluate \bench{gcd}, \bench{aes}, \bench{bp\_be}, and \bench{swerv\_wrapper} from OpenROAD on the CoPlace GP3D engine~\cite{fu2024coplace} as baseline with $\lambda{=}0$, and sweep $\lambda$ values for thermal-guided runs, using $512{\times}512$ bins per tier, proxy parameters $k{=}8$, $K{=}11$, $\sigma{=}2$, $\beta{=}10$ (2)--(4), maximal 5000 GP iterations, and 2500 PINN training steps. Chip $T_{p95}$ and $T_{\max}$ aggregate per-bin $\max(\Tpxy_0,\Tpxy_1)$ or $\max(\Tpinn_0,\Tpinn_1)$; $\Tpinn_{\ell}(u,v)=T_\theta(u,v,z_\ell)$ is sampled at $z_0{=}0$ and $z_1{=}1$. QoR is jointly reported as post-DP \HPWL{} and these chip thermal metrics (a.u.).

\begin{figure}[htbp]
\centering
\includegraphics[width=0.92\linewidth]{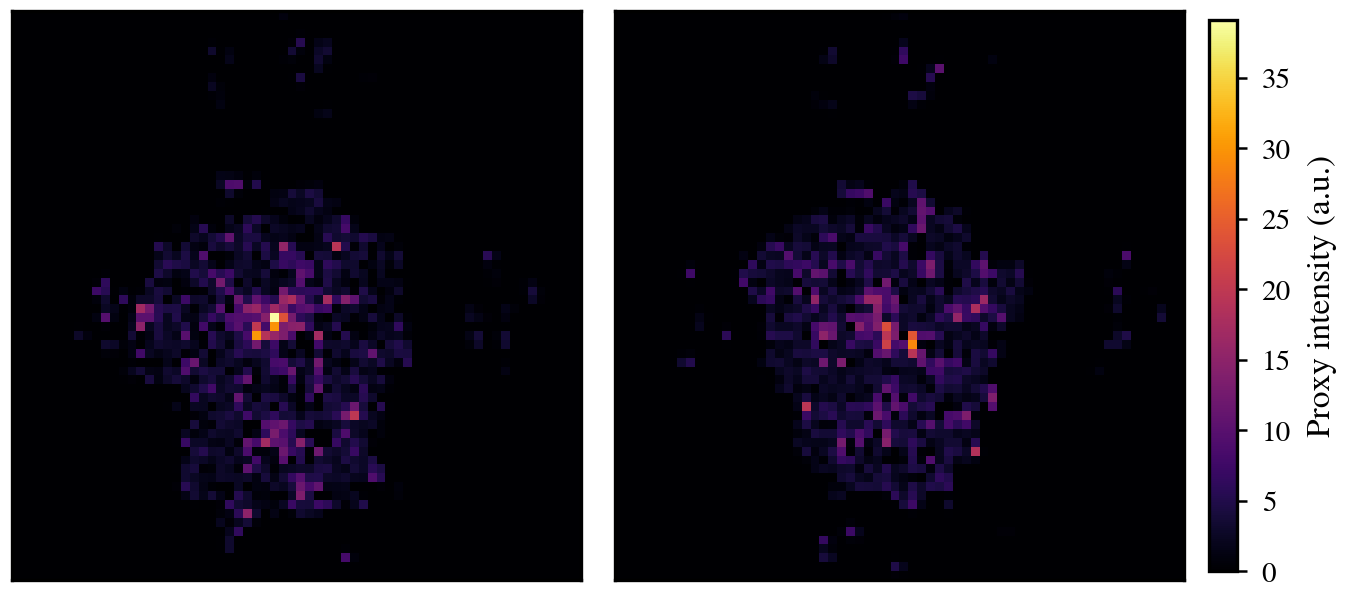}
\caption{Proxy chip $\max(\Tpxy_0,\Tpxy_1)$ of \bench{aes}.}
\label{fig:proxy_hero}
\end{figure}

\begin{figure}[htbp]
\centering
\begin{minipage}{0.48\columnwidth}
\centering
\includegraphics[width=\linewidth]{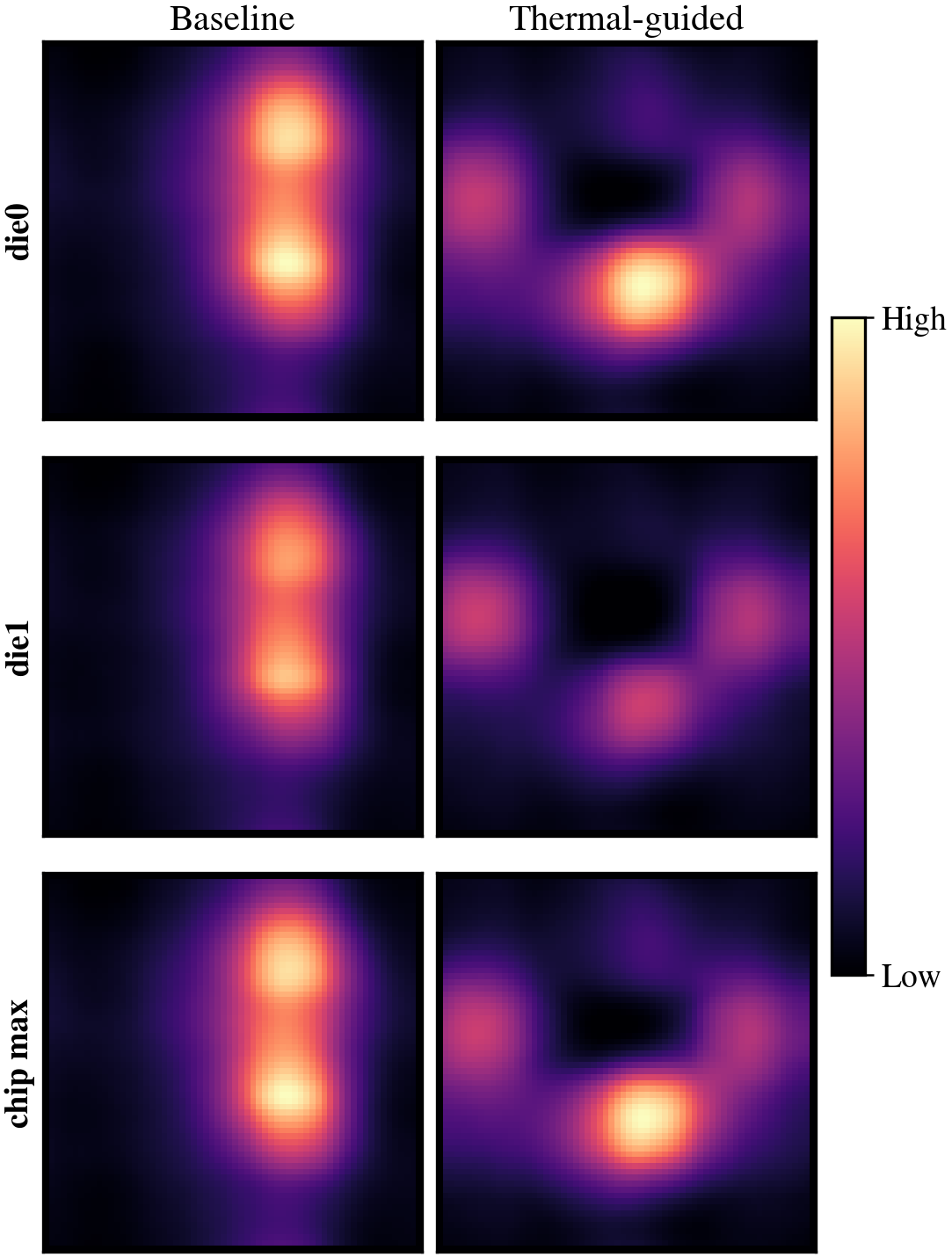}
\end{minipage}\hfill
\begin{minipage}{0.48\columnwidth}
\centering
\includegraphics[width=\linewidth]{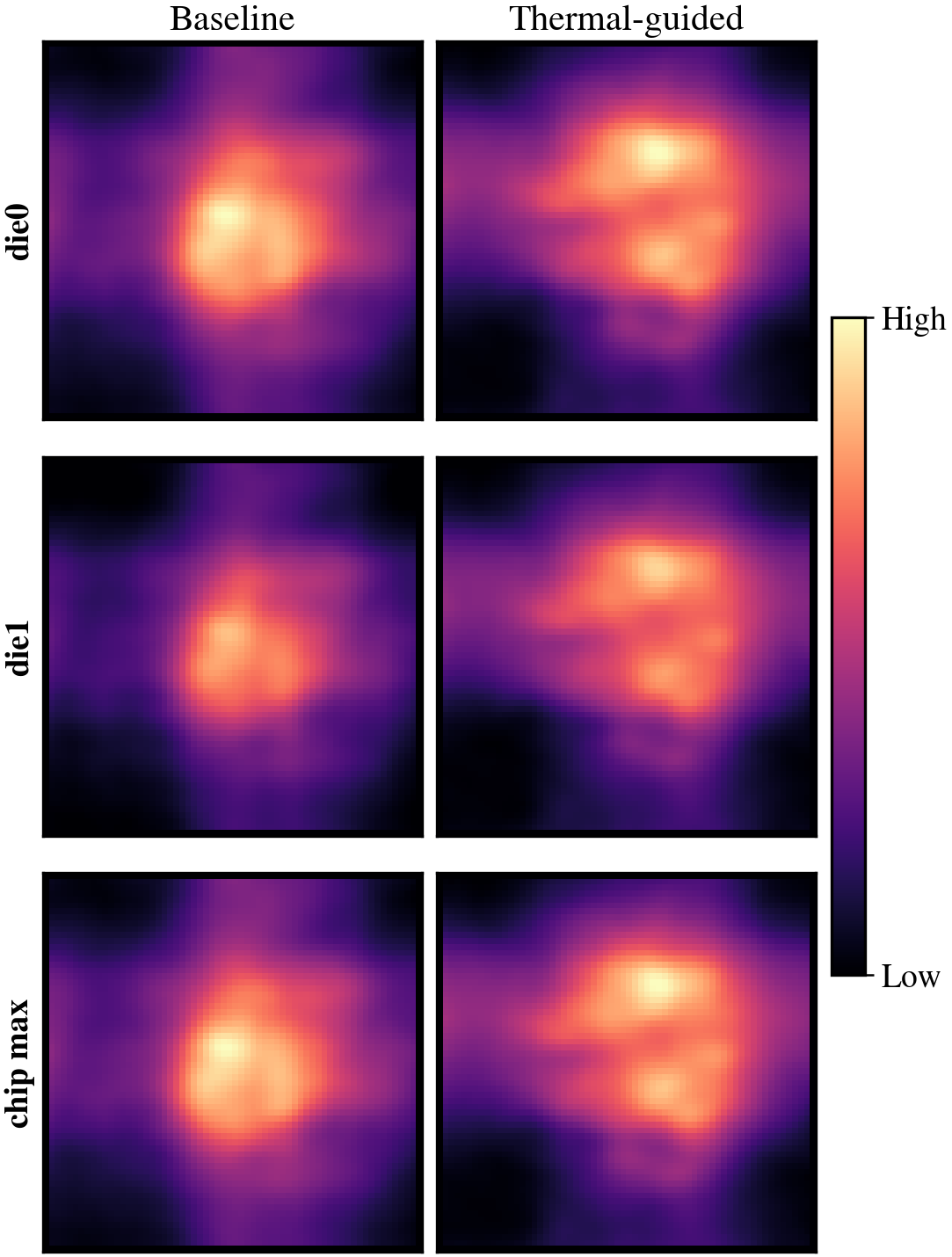}
\end{minipage}
\caption{PINN chip $\max(\Tpinn_0,\Tpinn_1)$ of \bench{swerv wrapper} and \bench{gcd}.}
\label{fig:pinn_heroes}
\end{figure}

Table~\ref{tab:hero_cases} lists representative cases with joint post-DP \HPWL{} reduction and chip \PINN{} cooling. Fig.~\ref{fig:proxy_hero} illustrates proxy hotspot mitigation on \bench{aes} ($\lambda{=}10$). Fig.~\ref{fig:pinn_heroes} (left) shows chip \PINN{} cooling on \bench{swerv}.

\begin{table}[htbp]
\caption{Joint post-DP $\Delta$\HPWL{} and chip $\Delta T$ gains.}
\label{tab:hero_cases}
\centering
\scriptsize
\setlength{\tabcolsep}{3pt}
\resizebox{\columnwidth}{!}{%
\begin{tabular}{|l|c|c|r|r|r|r|r|r|r|r|}
\hline
\multirow{2}{*}{\textbf{Bench}} & \multirow{2}{*}{\textbf{$\lambda$}} & \textbf{$\Delta$\HPWL{}} & \multicolumn{2}{c|}{\textbf{Proxy $\boldsymbol{\Delta T}$}} & \multicolumn{2}{c|}{\textbf{PINN $\boldsymbol{\Delta T}$}} & \multicolumn{2}{c|}{\textbf{\# Cells (Bottom)}} & \multicolumn{2}{c|}{\textbf{\# Cells (Top)}} \\
\cline{3-3}\cline{4-5}\cline{6-7}\cline{8-9}\cline{10-11}
 & & (\%) & \textit{$T_{p95}$ (\%)} & \textit{$T_{\max}$ (\%)} & \textit{$T_{p95}$ (\%)} & \textit{$T_{\max}$ (\%)} & \textit{Baseline} & \textit{\shortstack{Thermal-\\guided}} & \textit{Baseline} & \textit{\shortstack{Thermal-\\guided}} \\
\hline
\texttt{aes} & 300 & -10.7 & +3.0 & -33.6 & -18.3 & -18.6 & 7{,}256 & 7{,}523 & 7{,}547 & 7{,}280 \\
\hline
\texttt{bp\_be} & 600 & -32.2 & -1.9 & +0.2 & -9.8 & -10.0 & 24{,}458 & 30{,}291 & 26{,}934 & 21{,}101 \\
\hline
\texttt{swerv} & 300 & -11.9 & -1.6 & -11.5 & -7.9 & -10.0 & 49{,}612 & 56{,}772 & 48{,}501 & 41{,}341 \\
\hline
\end{tabular}
}
\end{table}

\textit{\bench{gcd} sensitivity.}
The 350-cell design isolates tier-partitioning hyperparameters. Hard assignment ($k{=}0$) keeps post-DP \HPWL{} within $\pm 3\%$ but raises chip $\Tpinn_{p95}$ by 7--18\%. Soft-$z$ achieves chip \PINN{} cooling (Fig.~\ref{fig:pinn_heroes}, right) only at a 3--5$\times$ \HPWL{} cost from cross-die migration.

\section{Conclusion}
This work proposes a decoupled F2F GP3D framework with a differentiable thermal proxy for gradient guidance and a post-convergence 3D \PINN{} auditor sharing unified tier-split heat grids. Swept $\lambda$ values tune this trade-off, yielding joint post-DP \HPWL{} reduction and chip hotspot suppression. Future work covers proxy calibration against industrial signoff simulators and refined power and partition models.

\bibliographystyle{IEEEtran}
\bibliography{references}
\end{document}